\documentclass[runningheads]{llncs}
\usepackage[T1]{fontenc}
\usepackage{graphicx}

\usepackage{amsmath,amssymb,amsfonts}%
\usepackage{algorithm}%
\usepackage{algorithmicx}%
\usepackage{algpseudocode}%
\usepackage{marvosym}

\makeatletter
\newenvironment{breakablealgorithm}
{
		\begin{center}
			\refstepcounter{algorithm}
			\hrule height.8pt depth0pt \kern2pt
			\renewcommand{\caption}[2][\relax]{
				{\raggedright\textbf{Algorithm~\thealgorithm} ##2\par}%
				\ifx\relax##1\relax 
				\addcontentsline{loa}{algorithm}{\protect\numberline{\thealgorithm}##2}%
				\else 
				\addcontentsline{loa}{algorithm}{\protect\numberline{\thealgorithm}##1}%
				\fi
				\kern2pt\hrule\kern2pt
			}
		}
		{
		\kern2pt\hrule\relax
	\end{center}
}
\begin{document}
\title{Maximum Weight \textbf{b}-Matching in Sliding Windows\thanks{This paper has been accepted for the 20th International Conference on Algorithmic Aspects in Information and Management (AAIM 2026).}}
%
%
\author{Chunjing Li\inst{1}\orcidID{0009-0008-8505-7247} \and
	Suning Gong(\Letter)\inst{2}\orcidID{0009-0007-1422-9155} \and
	Qingqin Nong\inst{1}\orcidID{0000-0002-0895-7793}}


\institute{School of Mathematical Science,
	Ocean University of China, Qingdao 
	266100, China, \email{1072767191@qq.com, qqnong@ouc.edu.cn}
	\and School of Mathematics and Statistics,
	Qingdao University, Qingdao 266071, China, \email{sngong@qdu.edu.cn}
}
%
%
%
%
\maketitle              
\begin{abstract}
We study the maximum weight \textbf{b}-matching problem in the sliding window model, a time-aware variant of the single-pass semi-streaming model where only the most recently observed edges remain active.
We introduce a deterministic algorithm that achieves an improved approximation ratio of $3+\epsilon$, while adhering to the requirements of the semi-streaming model.
Our approach integrates semi-streaming \textbf{b}-matching techniques with the smooth histogram framework, carefully adapted to handle data expiration. 
This is the first algorithm that breaks the $(4+\varepsilon)$-approximation barrier for this problem in the sliding window model under streaming-compatible resource limits.


\end{abstract}

\section{Introduction}\label{sec1}
Consider an undirected graph \( G = \left(V, E\right) \) with $|V|=n$, where each vertex \( v \in V \) is associated with a capacity \( b_v \in \mathbb{Z}^+ \). A $\mathbf{b}$-matching is a subset of edges \( M \subseteq E \) where each vertex \( v \) has at most \( b_v \) incident edges contained in \( M \). 
Given a non-negative weight function \( w : E \rightarrow \mathbb{R}^+ \), the objective of the maximum weight $\mathbf{b}$-matching problem is to compute a $\mathbf{b}$-matching \( M \) that maximizes the total weight \( w\left(M\right) = \sum_{e \in M} w\left(e\right) \).


In the offline setting, the maximum weight $\mathbf{b}$-matching problem admits polynomial time algorithms \cite{Alexander}. However, such algorithms may be impractical for massive graphs due to their computational and memory demands.
This motivates the streaming model, where edges arrive sequentially and algorithms operate under strict space constraints.

In the classical streaming model, only polylogarithmic space is allowed, which is insufficient to store even a feasible matching (requiring $\Omega(n)$ space). This leads to the semi-streaming model, which permits $O(m\cdot \mathrm{polylog}(m))$ space, where $m$ is the maximum size of a feasible solution. Most matching algorithms are studied in this model. In particular, Levin and Wajc~\cite{levin2021streaming} gave a $(3+\varepsilon)$-approximation algorithm for maximum weight $\mathbf{b}$-matching, later improved to $(2+\varepsilon)$ by Huang and Sellier~\cite{huang2024semi}, closing the gap to that of the simple maximum weight matching.

The sliding window model further restricts the streaming setting by considering only the most recent $L$ edges, with older edges expiring over time. This model captures dynamic scenarios but introduces additional challenges due to implicit deletions. A key tool in this setting is the smooth histogram framework of Braverman and Ostrovsky~\cite{braverman2007smooth}.

Although sliding window algorithms have been studied for over two decades \cite{datar2002maintaining}, it was not until 2013 that Crouch et al. \cite{crouch2013dynamic} first applied them to graph problems.
They proposed sliding window algorithms for fundamental problems such as connectivity, spanning subgraphs, spanning trees, and matchings. 
In particular, they used the smooth histogram technique to maintain approximate maximum matching in the sliding window model, achieving a $(3+\varepsilon)$-approximation for maximum cardinality matching and a $9.027$-approximation for maximum weight matching.
Subsequently, Crouch and Stubbs \cite{crouch2014improved} improved the results for the maximum weight matching problem by reducing the maximum-weight matching problem to a polylog number of copies of the maximum cardinality matching problem, introducing a $\left(6+\varepsilon\right)$-approximation algorithm. 
Later, Biabani et al. \cite{biabani2021maximum} achieved a $\left(3.5+\varepsilon\right)$-approximation result in $O\left(n\cdot \mathrm{poly} \left(\log n\right)\right)$ space by using smooth-histogram techniques. 
Alexandru et al. \cite{alexandru2022improved} further improved the approximation ratio to $3+\varepsilon$ in 2022 by leveraging the fact that the sum of the reduced weights is a lower bound on the weight of the matching produced by the algorithm \cite{ghaffari2017simplified}. 
In parallel, Subrahmanya \cite{subrahmanya2021vertex} explored the duality between maximum cardinality matching and minimum vertex cover, and proposed a $\left(3+\varepsilon\right)$-approximation algorithm for the minimum vertex cover problem in the sliding window model. 
More generally, Biabani et al. \cite{biabani2021maximum} proved that for any monotone, non-negative, and subadditive objective function, an $\alpha$-approximation algorithm in the standard streaming model implies a $(2\alpha+\varepsilon)$-approximation algorithm in the sliding window model under the same constraints.


For maximum weight $\mathbf{b}$-matching, the best known approximation ratio in the sliding window model is $4+\varepsilon$, obtained via generic reductions. Whether this barrier can be improved under streaming constraints remains open.

\textbf{Main Contribution.} We study the maximum weight $\mathbf{b}$-matching problem in the sliding window model. We present a deterministic $(3+\varepsilon)$-approximation algorithm for any constant $\varepsilon \in (0,1/10]$, improving upon the previous ratio of $4+\varepsilon$.
Our algorithm maintains $O\left(\frac{\left|M_{\max}\right|}{\varepsilon^{2}} \cdot \log \frac{W}{\varepsilon} \cdot \log\left(W \cdot \left|M_{\max}\right|\right)\right)$ edges in memory 
and processes each arriving edge in $O\left(\frac{1}{\varepsilon^{2}}\cdot \log^{2}\left(W \cdot \left|M_{\max}\right|\right)\right)$ time,
where $|M_{\max}|$ denotes the size of a maximum cardinality \textbf{b}-matching
and $W$ is the maximum ratio between two non-zero weights.
Under the general assumption that edge weights can be represented using $O(\log{n})$ bits, the total space usage becomes
$O\left(\left|M_{\max}\right| \mathrm{poly} \left(\log\left|M_{\max}\right|\right)\right)$,
and the update time per element is $O\left(\mathrm{poly} \left(\log\left|M_{\max}\right|\right)\right)$, 
which meets the requirements of the streaming model.
Technically, our approach combines streaming $\mathbf{b}$-matching techniques with the smooth histogram framework, with adaptations to handle edge expiration.
This is the first result to break the $(4+\varepsilon)$-approximation barrier for maximum weight $\mathbf{b}$-matching in the sliding window model under streaming constraints.

\section{Preliminaries}\label{sec2}

Consider an undirected simple graph \( G = \left(V, E\right) \) with $\left|V\right|=n$ and a weight function $w:E\rightarrow \mathbb{R}^{+}$. Each vertex \( v \in V \) is assigned a non-negative integer capacity \( b\left(v\right)\in \mathbb{Z}^{+} \), A \textbf{b}-matching is a subset of edges \( M \subseteq E \) such that for every vertex \( v \), the number of edges in \( M \) incident to \( v \) does not exceed \( b\left(v\right) \).
The maximum weight \textbf{b}-matching problem aims to find a \textbf{b}-matching \( M \subseteq E \) such that the weight $ w\left(M\right)=\sum_{e\in M}w\left( e \right) $ is maximized. 

In the semi-streaming model, it is assumed that the vertex set of the graph $G=\left(V,E\right)$ is predetermined, while the edges arrive sequentially in a specific order $e_{1}, e_{2},\cdots ,e_{t}$. 
The sliding window model, as a special case of the semi-streaming model, only considers the last \( L \) elements that arrive in the stream during the computation. These elements are considered to belong to the active window $W_{t}=\{e_{i}:\max\left(t-L+1,1\right)\leq i \leq t\}$ at time $t$. Elements within the active window are regarded as active, while elements outside this scope are marked expired. The size of the sliding window is \( L \). The maximum weight \( \textbf{b} \)-matching problem in the sliding window setting is
\begin{align*}
	\text{Maximize}~&~\sum_{e \in W_{t}} w(e) x(e) \nonumber\\
	\text{subject to}~&~\sum_{e \in \delta(v)} x(e) \leq b(v) \quad \forall v \in V,\\
	&~x(e) \in \{0, 1\} \quad \forall e \in E,
\end{align*}
where \( x(e) \) is an indicator function and \( \delta(v) \) denotes the set of edges incident to the vertex \( v \).

Throughout the paper, for a graph $G_{t}=(V, W_{t})$ with dynamically arrived edges in a stream, we denote the maximum weight \textbf{b}-matching by $M_{opt}(W_{t})$. 
An $\alpha$-approximation algorithm, where $\alpha >1 $, is a polynomial-time algorithm for an optimization problem that guarantees its solution is within a factor $\alpha$ of the optimal solution. 
In this paper, an $\alpha$-approximation algorithm for the maximum weight \textbf{b}-matching problem in the sliding window model is referred to \(w(M_{alg}\left({W_{t}}\right)) \geq \frac{1}{\alpha} \cdot w\left(M_{opt}\left(W_{t}\right)\right)\) at time $t$, where $M_{alg}\left({W_{t}}\right)$ is the solution returned by algorithm.

\section{Maximum Weight \textbf{b}-Matching in Streaming Model}

In this section, we introduce the Incremental-Stream algorithm (Algorithm \ref{suanfa1}) that is repeatedly invoked within Algorithm \ref{alg:lookahead}.
Huang and Sellier \cite{huang2024semi} 
proposed a semi-streaming algorithm for weighted $\mathbf b$-matching achieving a $(2+\varepsilon)$-approximation using $O(\log_{1+\varepsilon}(W/\varepsilon)\cdot |M_{\max}|)$ space, where $M_{\max}$ denotes a maximum cardinality $\mathbf b$-matching and $W$ is the maximum ratio between non-zero weights.

\textbf{Overview of Algorithm \ref{suanfa1}.}
Algorithm~\ref{suanfa1} is a streaming subroutine that decides whether an incoming edge $e=(u,v)$ should be pushed onto stack $S$. Given a stream $\mathcal{S}$, when element $e$ arrives, the current stack $S$, gain value $g\left(\cdot\right)$, and potential function queue collection $Q_{v}$ reflects the cumulative results of processing all elements that arrived early than $e$.
It checks whether the weight $w(e)$ exceeds the sum of the minimum potentials at its endpoints, i.e., $ \min_{e\in \{\bar{Q}_{u,1},\cdots,\bar{Q}_{u,b_{u}}\}}w_{u}(e)+ \min_{e\in \{\bar{Q}_{v,1},\cdots,\bar{Q}_{v,b_{v}}\}}w_{v}(e)$, where $w_{u}(\cdot)$ is defined as the potential function of vertex $u$. 
If so, $e$ is inserted into one queue of each endpoint, with gain $g(e)=w(e)-\sum_{u\in e} w_u(e)$, and the potentials are updated accordingly.
For each vertex $u$, $w_u(e)$ equals the cumulative gain of edges preceding (and including) $e$ in $u$’s queue. We use $Q.\mathrm{push}(e)$ for insertion. For an empty queue $Q_{v,i}$, define $\bar{Q}_{v,i}=\bot$ and $w_v(\bot)=0$. Each edge $e$ maintains, for each endpoint $u\in e$, a pointer $r_u(e)$ to its immediate predecessor in the queue of \( u \).

\renewcommand{\algorithmicrequire}{Input:}
\renewcommand{\algorithmicensure}{Output:}
\begin{algorithm}
	\caption{Incremental-Stream($S,e$)} \label{suanfa1}
	\begin{algorithmic}[1]
		\Require A stack $S$ with maintained gain value $g\left(e^{\prime}\right)$ of every element  $e^{\prime}$ in $S$, a queue collection $Q_{v}=(Q_{v,1},\cdots,Q_{v,b_{v}})$ and a potential function $w_{v}(\cdot)$, and a new edge $e$ to be processed.
		\Ensure The gain value $g\left(e^{\prime}\right)$ of every element  $e^{\prime}$ in $S$, and a stack $S$ with gain value $g\left(e^{\prime}\right)$ of every element  $e^{\prime}$ in $S$, a queue collection $Q_{v}=(Q_{v,1},\cdots,Q_{v,b_{v}})$ and a potential function $w_{v}(\cdot)$.
		\Statex \underline{Processing the new element $e$ incrementally:}        
		\For { $ u \in e $  }\label{1_1}
		\State $ w_{u}^{*}(e)\leftarrow\min\{w_{u}(\bar{Q}_{u,i}):1\leq i\leq b_{u}\} $\label{2_4}
		\State $ q_{u}(e)\leftarrow i\text{ such that }w_{u}(\bar{Q}_{u,i})=w_{u}^{*}(e) $
		\EndFor
		\If{ $ w(e) \geq (1+\varepsilon)\sum_{u\in e}w_u^*(e) $ }\label{7}
		\State $ g(e)\leftarrow w(e)-\sum_{u\in e}w_u^*(e) $\label{8}
		\State $S\leftarrow S\cup \{ e\}$\label{9}
		\For{$u\in e$}\label{10}
		\State $w_{u}(e)\leftarrow w_{u}^{*}(e)+g(e)$\label{11}
		\State $r_{u}(e)\leftarrow \bar{Q}_{u,q_{u}(e)}$\label{12}
		\State $Q_{u,q_{u}(e)}.\text{ push }(e)$\label{13}
		\EndFor\label{14}
		\EndIf      \label{15}    
		\State \textbf{return} $\left(\text{gain function }g:S\rightarrow \mathbb{R}^{+},\text{ stack }S\right)$
	\end{algorithmic}
\end{algorithm}

For each discarded element $e\notin S$, we set $g\left(e\right)=0$ and $w_{u}(e)=w_{u}^{*}(e) $ for each $u\in e$.  Recall that $w_{u}(\bar{Q}_{u,i}) $ is defined as the potential function of queue $Q_{u,i}$'s top element. Let $w_{u}(\bar{Q}_{u})=\sum_{i=1}^{b_{u}}w_{u}(\bar{Q}_{u,i}) $. Throughout this paper, $M_{opt}(E)$ will always refer to the best solution for the consider problem of graph $G(V,E)$. 

Given a stream $\mathcal{S}$, we iteratively apply Algorithm \ref{suanfa1} to each element $e$. If $w\left(e\right)$ is greater than the threshold defined above, it is placed into one queue $ Q_{u,q_{u}\left(e\right)}\left(1\leq q_{u}\left(e\right)\leq b_{u} \right)$ of $u$ for each $u\in e$. Define $P_{u,e}=\{e^{\prime}\in Q_{u,q_{u}(e)}: e^{\prime}\text{ is earlier than }e\text{ pushed onto } Q_{u,q_{u}\left(e\right)}\} $.
We present two useful propositions that capture the key properties of the gain and potential functions. The proofs are omitted due to space constraints.

\begin{proposition} \label{lem:edge_weights}
	Whether the element $e$ is pushed onto the stack or not, we have
    $w_u(e) = \sum_{e'\in P_{u,e}} g(e')$,
and if $e\in \{u,v\}\in S $, we have
		$w(e) = g(e) + \sum_{u \in e} \sum_{e' \in P_{u,e}\setminus\{e\}} g(e')$.
\end{proposition}

\begin{proposition}\label{lem:nodebased_weights}
	For $e\in \mathcal{S}$, we have
$w(e)\leq(1+\varepsilon)\cdot\left(w_{u}\left(e\right)+w_{v}\left(e\right)\right) $.
\end{proposition}

\begin{corollary}\label{corollary}
	Let $e = \{u, v\} \in \mathcal{S}$. Then we have
		$w(e)\leq (1+\varepsilon)\cdot \sum_{u\in e}\sum_{e^{\prime}\in {P_{u,e}}}g(e^{\prime})$.
\end{corollary} 

\section{Sliding Window Algorithm for Maximum Weight \textbf{b}-Matching}\label{sec3}

In this section, we describe the main algorithm and its subroutines, together with several basic observations.

\textbf{Overview of Algorithm \ref{alg:lookahead}.} Our algorithm is based on the smooth-histogram techniques developed by Braverman and Ostrovsky \cite{braverman2007smooth} for estimating statistics on sliding windows. 
 
Our approach integrates frameworks from \cite{braverman2007smooth,biabani2021maximum,krauthgamer2022almost}. 
The core idea is that at any time $t$, we maintain $k+1$ stacks computing simultaneously, with $k$ bounded by a logarithmic order. All stacks correspond to the maximum weight \textbf{b}-matching problem in the semi-streaming model.
More specifically, whenever a new element arrives, we create a new stack for substream $\mathcal{S}_i$ of elements since from this element, and initialize its instance state: queue collection $Q_{v}$ and potential function $w_{v}\left(\cdot\right)$. Then Algorithm \ref{suanfa1} is invoked for every stack $ S_{i} $ to process the new element $e_{t}$.
It takes $ S_{i} $ and $e_{t}$ as input and returns two components: an additive function $ g^{ \mathcal{S}_{i} } (\cdot)$ and new stack $S_{i}$,
where $ g^{ \mathcal{S}_{i} } (\cdot)$ denotes the sum of gain of edge $e\in \mathcal{S}_{i} $.
To save space, starting from the stack with the current index, we search for the stack with the largest index whose returned result differs by no more than a factor of $\beta$ from it, and then delete all stacks between these two. If no such stack exists, we proceed to the next adjacent stack. Repeat this process until all stacks have been traversed.
Renumber the existing stacks. To ensure that at most one stack contains expired elements, we delete $S_{1}$, if stack $S_{2}$ also contains expired elements. Finally, we return the result $M_{alg}^{S_{1}}$ if $S_{1}\subseteq W_{t}$, and the result $M_{alg}^{S_{2}}$ otherwise.

\begin{breakablealgorithm}
	\caption{Sliding-Window$ \left(\mathcal{S},w,\textbf{b},L \right)$ 
	}\label{alg:lookahead}
	\begin{algorithmic}[1] 
		\Require A stream $\mathcal{S}$, a weight function $w$, the capacity of vertices $\textbf{b}$, the size of active window $L$.
		\Ensure A $\textbf{b}$-matching $M_{alg}$.
		\State $ k \leftarrow 0 $  be the number of stacks.
		\While{a new item $e$ in stream $\mathcal{S}$ is revealed at time $t$}\label{1_2}
		\State Create an empty stack $S_{k+1}$ for substream of elements arriving at or after time $t$, denote the substream as $\mathcal{S}_{k+1}$ and initialize its instance state: $Q_{v}^{\mathcal{S}_{k+1}}\leftarrow(Q_{v,1}^{\mathcal{S}_{k+1}}=\emptyset,\cdots,Q_{v,b_{v}}^{\mathcal{S}_{k+1}}=\emptyset)$ and a potential function $w_{v}^{\mathcal{S}_{k+1}}(\cdot)$ with $w_{v}^{\mathcal{S}_{k+1}} (\bot)=0 $, for each $ v\in V$.     
		\State $\left(g^{\mathcal{S}_{i}}\left(\cdot\right),S_{i}\right)\gets$ Incremental-Stream$\left(S_{i},e\right)$, for $i=1,\cdots, k+1$.\Comment{Update each stack $S_{i}$ and its instance state.}
		\State $i\gets1$
		\While{$i<k$}\label{1_6}
		\State Let $j>i$ be the largest index for which $\sum_{e\in \mathcal{S}_{j}}g^{\mathcal{S}_{j}}(e)\geq(1-\beta)\cdot \sum_{e\in \mathcal{S}_{i}}g^{\mathcal{S}_{i}}(e)$.\label{1_7}
		\If{no such \( j \) exists} 
		\State \( j \gets i + 1 \)
		\EndIf
		\State Delete stacks $S_{r}$ for $i<r<j$.\label{1_11}
		\State \( i \gets j \)
		\EndWhile\label{1_13}
		\State Renumber stacks.
		\If{$S_{2}$ exists and $S_{2} \nsubseteq W_{t}$ }
		\State Delete stack  $S_{1}$.
		\State Let \( k \) be number of remaining stacks.
		\State Renumber stacks.
		\EndIf
		\EndWhile\label{1_20}
		\If{ $S_{1}\subseteq W_{t}$}
		\State \textbf{return}  $M_{alg}^{S_{1}}\leftarrow$ Greedy-Construction$\left(S_{1}\right)$
		\Else
		\State \textbf{return} $M_{alg}^{S_{2}}\leftarrow$ Greedy-Construction$\left(S_{2}\right)$
		\EndIf
	\end{algorithmic}
\end{breakablealgorithm}
\textbf{Overview of Algorithm \ref{suanfa3}.}
Let $S$ be a stack that stores all the edges from the queue collection $ Q_{v} $ for each $v$ in $V$. According to the structure feature of stack that elements are added last and removed first, the Algorithm \ref{suanfa3} is performed in the reverse order of elements entering the stack. Once an element is added to the matching, the elements in the same queue with it will no longer be considered.

\begin{breakablealgorithm}
	\caption{Greedy-Construction$\left(S\right)$} \label{suanfa3}
	\begin{algorithmic}[1]
		\Require A stack $S$.
		\Ensure A \textbf{b}-matching $M$.
		\State $ M\leftarrow\emptyset $
		\State $ \forall e\in S:z_{e}\leftarrow1 $
		\While {$ S\neq $ emptystack }
		\State $e\leftarrow S.pop()$
		\If { $ z_{e}\neq 0 $  }\label{3_5}
		\State $M\leftarrow M\cup\{e\} $
		\For{$u\in e$}
		\State $ c\leftarrow e $
		\While{$c\neq \bot$}
		\State $z_{c}\leftarrow0$
		\State $c\leftarrow r_{u}(c)$
		\EndWhile
		\EndFor
		\EndIf
		\EndWhile
		\State \textbf{return } $M$ 
	\end{algorithmic}
\end{breakablealgorithm}

\section{Performance Analysis of Sliding-Window Algorithm}\label{sec4}

In this section, we provide the approximation ratio and space complexity analysis of Algorithm \ref{alg:lookahead} for the maximum weight \textbf{b}-matching problem. To begin with, we present the framework for processing the approximation ratio.

\textbf{Proof Framework.} 
It is straightforward to observe that if Algorithm \ref{alg:lookahead} returns the result $M_{alg}^{S_{1}}$, then its approximation ratio is identical to that of the underlying streaming algorithm, which is $2+\varepsilon$. Therefore, the key focus is the scenario where Algorithm \ref{alg:lookahead} returns the result $M_{alg}^{S_{2}}$. 

We consider an arbitrary continuous substream $\mathcal{S}$ with $W_{t}\subseteq \mathcal{S}$, and partition it into three contiguous substreams $\mathcal{A},\mathcal{B},\mathcal{C}$. We derive an upper bound for $w\left(M_{opt}\left(W_{t}\right)\right)$ based on $w\left(M_{opt}\left(\mathcal{S}\right)\right)$. Since $W_{t}\subseteq \mathcal{S}$, the upper bound for $w\left(M_{opt}\left(\mathcal{S}\right)\right)$ also applies to $w\left(M_{opt}\left(W_{t}\right)\right)$. To proceed, we decompose $w\left(M_{opt}\left(\mathcal{S}\right)\right)$ into two components: $w\left(M_{opt}\left(\mathcal{S}\right)\cap\mathcal{AB} \right)$ and $w\left(M_{opt}\left(\mathcal{S}\right)\cap\mathcal{C}\right)$. We then establish individual upper bounds for each component.

For ease of analysis, we present Algorithm \ref{suanfa4} \cite{huang2024semi}, which essentially processes the input stream by repeatedly invoking Algorithm \ref{suanfa1} for each element and ultimately calls Algorithm \ref{suanfa3} to produce the final output. Crucially, Algorithm \ref{suanfa1} is executed without intermediate anything outputs—only the stack state after processing the last element is preserved, after which Algorithm \ref{suanfa3} is invoked. Notably, for any given substream $ \mathcal{S}$, Algorithm \ref{suanfa4} yields identical results (including the final stack, gain values $g\left(\cdot\right)$, queue collection $Q_{u}$ and potential function $w_{u}\left(\cdot\right)$) to those obtained by iteratively applying Algorithm 1 to each element of 
$\mathcal{S}$ followed by Algorithm \ref{suanfa3}.

\floatname{algorithm}{Algorithm}
\begin{algorithm}
	\caption{Stream($\mathcal{S}$)} \label{suanfa4}
	\begin{algorithmic}[1]
		\Require Stream $\mathcal{S}$.
		\Ensure A \textbf{b}-matching $M$.
		\State Construct a stack $S\leftarrow\emptyset$, a queue collection $Q_{v}^{\mathcal{S}}\leftarrow(Q_{v,1}^{\mathcal{S}}=\emptyset,\cdots,Q_{v,b_{v}}^{\mathcal{S}}=\emptyset)$ and a potential function function $w_{v}^{\mathcal{S}}(\cdot)$ with $w_{v}^{\mathcal{S}} (\bot)=0,\quad\forall v\in V$.      
		\For {edge $ e$ from the stream $\mathcal{S}$}
		\State $\left(g^{\mathcal{S}_{i}}\left(\cdot\right),S_{i}\right)\gets$ Incremental-Stream$\left(S_{i},e\right)$, for $i=1,\cdots, k+1$.\Comment{Update each stack $S_{i}$ and its instance state.}
		\EndFor
		\State \textbf{return} $M\leftarrow$Greedy-Construction$\left(S\right)$
	\end{algorithmic}
\end{algorithm}

We first define some notation.

\textbf{Notations.} 
Let $G(V, E)$ be a simple weighted graph where edges arrive in a streaming fashion, forming a stream $\mathcal{S}$.
We partition the stream $\mathcal{S}$ into three disjoint consecutive substreams $\mathcal{A},\mathcal{B}$, and $\mathcal{C}$. 
For notational convenience, let $\mathcal{X} \in \{\mathcal{A}, \mathcal{B}, \mathcal{C}, \mathcal{AB}, \mathcal{BC}\}$. 
Let $M_{opt}(\mathcal{ABC})$ denote the maximum weight \textbf{b}-matching computed over the entire stream $\mathcal{ABC}$, and let $M_{opt}(\mathcal{ABC}) \cap \mathcal{X}$ denote the subset of these edges that belong to the substream $\mathcal{X}$.
The following definitions assume that Algorithm~\ref{suanfa4} is executed on the substream $\mathcal{X}$:

\begin{itemize}
	\item[-] $M_{alg}^{\mathcal{X}}$: the \textbf{b}-matching returned by Algorithm \ref{suanfa4} on input $\mathcal{X}$.
	\item[-] $g^{\mathcal{X}}\left(e\right)$: the gain value assigned to edge $e\in E$ when Algorithm \ref{suanfa4} is applied to $\mathcal{X}$.
	\item[-] $w^{\mathcal{X}}_{u}\left(\cdot \right)$: the potential function of vertex $u\in V$ under Algorithm \ref{suanfa4} on $\mathcal{X}$.
	\item[-] $S^{\mathcal{X}}$: the final stack when Algorithm \ref{suanfa4} is run on $\mathcal{X}$.
	\item[-] $Q^{\mathcal{X}}_{u,i}$: the $i$-th queue of vertex $u\in V$ under Algorithm \ref{suanfa4} on $\mathcal{X}$, where $i = 1, \dots, b_u$. 
	Let $Q^{\mathcal{X}}_{u}=\cup_{i=1}^{b_{u}}Q^{\mathcal{X}}_{u,i}$. 
	\item[-] $\bar{Q}^{\mathcal{X}}_{u,i}$: the top element of queue $Q^{\mathcal{X}}_{u,i}$, where $i=1,\cdots, b_{u}$. Let $\bar{Q}^{\mathcal{X}}_{u}=\cup_{i=1}^{b_{u}}\bar{Q}^{\mathcal{X}}_{u,i}$. 
	\item[-] $\delta^{\mathcal{X}}(u)$: the set of edges in $\mathcal{X}$ incident to vertex $u$.
	\item[-] $P_{u,e}^{\mathcal{X}}=\{e^{\prime}\in \mathcal{X}: e^{\prime}\in Q^{\mathcal{X}}_{u,q_{u}(e)}  \text{ and }t_{e^{\prime}}^{\mathcal{X}}\leq t_{e}^{\mathcal{X}}\}$, where $t_{e^{\prime}}^{\mathcal{X}}$ and $t_{e}^{\mathcal{X}}$ denote the arrival times of edges $e^{\prime}$ and $e$ in the substream $\mathcal{X}$.
\end{itemize}

Next, in Lemma \ref{lem:stream_property} and Lemma \ref{upperbound2}, we respectively provide upper-bounds on the contributions of substreams $\mathcal{AB}$ and $\mathcal{C}$ to the optimal value $M_{opt}(\mathcal{ABC})$ of the maximum weight \textbf{b}-matching problem on the stream $\mathcal{ABC}$.

Suppose we execute Algorithm \ref{suanfa4} on any substream $\mathcal{AB}$. Without loss of generality, for each vertex $u$, sort its $b_{u}$ queues into $Q_{u,1}^\mathcal{AB}, Q_{u,2}^\mathcal{AB},\cdots,Q_{u,b_{u}}^\mathcal{AB} $, in descending order based on the potential function value $w_{u}^{\mathcal{AB}}(\bar{Q}_{u,i}^\mathcal{AB})$ of the top elements $\bar{Q}_{u,i}^{\mathcal{AB}}$ of each queue, for $i=1,\cdots,b_{u}$. For simplicity, for each $u\in V$, denote $n_{u}=\left|\delta^{\mathcal{AB}}(u)\cap M_{opt}(\mathcal{ABC})\right|$.

\begin{lemma}\label{lem:stream_property}
	For any stream $\mathcal{S}=\mathcal{ABC}$, it holds that
	\begin{equation*}
		w(M_{opt}\left(\mathcal{ABC}\right)\cap \mathcal{AB})\leq 2(1+\varepsilon)\cdot \sum_{e\in \mathcal{AB}}g^{\mathcal{AB}}\left(e\right)
		-(1+\varepsilon)\cdot\sum_{u\in V}\sum_{i=n_{u}+1}^{b_{u}}w_{u}^{\mathcal{AB}}\left(\bar{Q}_{u,i}^{\mathcal{AB}}\right).
	\end{equation*}
\end{lemma}
{\it Proof}
	Consider the graph $G\left(V,\mathcal{AB}\right)$ and assume that Algorithm \ref{suanfa4} runs on the input stream $\mathcal{AB}$. For any $u\in V$ and $i\in \{1,\cdots,b_{u}\}$, assume the elements of the queue $Q_{u,i}^{\mathcal{AB}}$ from bottom to top are $e_{1}^{i},\cdots,e_{k_{i}}^{i} $. Note that $g^{\mathcal{AB}}(e)\geq 0$, for all $e\in \mathcal{AB}$. Therefore, based on Proposition \ref{lem:edge_weights}, the potential function satisfies
	\begin{equation*}
		w_{u}^{\mathcal{AB}}\left(e_{j}^{i}\right)\geq  w_{u}^{\mathcal{AB}}\left(e_{j^{\prime}}^{i}\right) ,\quad\forall j^{\prime}\leq j.
	\end{equation*}
	For any two different queues $Q_{u,i}^{\mathcal{AB}}$ and 
	$Q_{u,j}^{\mathcal{AB}}$, suppose $w_{u}^{\mathcal{AB}}\left(e_{k_{i}}^{i}\right)\leq w_{u}^{\mathcal{AB}}\left(e_{k_{j}-1}^{j}\right)$. Then according to line \ref{1_1} to line \ref{15} of Algorithm \ref{suanfa1}, when $e_{k_{j}}^{j}$ arrived, it would be added into $Q_{u,i}^{\mathcal{AB}}$, leading to a contradiction. 
	Thus, for any $i=1,\cdots,b_{u}$, we have 
	\begin{equation*}
		w_{u}^{\mathcal{AB}}\left(\bar{Q}_{u,i}^{\mathcal{AB}}\right)\geq w_{u}^{\mathcal{AB}}\left(e\right), \quad\forall e\in Q_{u}^{\mathcal{AB}}\setminus \bar{Q}_{u}^{\mathcal{AB}}. 
	\end{equation*}
	
	Because that for each vertex $u$, we sort its $b_{u}$ queues into $Q_{u,1}^\mathcal{AB}, Q_{u,2}^\mathcal{AB},\cdots,Q_{u,b_{u}}^\mathcal{AB} $, in descending order based on the potential function value $w_{u}^{\mathcal{AB}}(\bar{Q}_{u,i}^\mathcal{AB})$, for $i=1,\cdots,b_{u}$. Then  for any $u\in V$ and any \textbf{b}-matching $M$ of $G(V,\mathcal{AB})$, we have 
	$\sum_{i=1}^{\left|M\cap\delta^{\mathcal{AB}}(u)\right|}w_{u}^{\mathcal{AB}}\left(\bar{Q}_{u,i}^{\mathcal{AB}}\right)\geq w_{u}^{\mathcal{AB}}\left(M\cap \delta^{\mathcal{AB}}(u)\right)$. 
	
	By Proposition \ref{lem:edge_weights}, we have
	\begin{align*}
		w_{u}^{\mathcal{AB}}\left(\bar{Q}_{u}^{\mathcal{AB}}\right)
		&=\sum_{i=1}^{b_{u}}w_{u}^{\mathcal{AB}}\left(\bar{Q}^{\mathcal{AB}}_{u,i}\right)
		=\sum_{i=1}^{b_{u}}\sum_{e\in Q^{\mathcal{AB}}_{u,i}}g^{\mathcal{AB}}\left(e\right)
		=g^{\mathcal{AB}}\left(Q_{u}^{\mathcal{AB}}\right)\\
		&=g^{\mathcal{AB}}\left(\delta^{\mathcal{AB}}\left(u\right)\cap S^{\mathcal{AB}}\right)
		=g^{\mathcal{AB}}\left(\delta^{\mathcal{AB}}\left(u\right)\right),
	\end{align*}
	where the last equality follows from the fact that $g^{\mathcal{AB}}\left(e\right)=0$ for all edges $e\notin S^{\mathcal{AB}}$.
	
	For any edge $e^{*}=\{u,v\}\in M_{opt}(\mathcal{ABC})\cap \mathcal{AB}$, using Proposition \ref{lem:nodebased_weights}, we have 
$w(e^{*})\leq(1+\varepsilon)\cdot\left(w_{u}^{\mathcal{AB}}(e^{*})+w_{v}^{\mathcal{AB}}(e^{*})\right)$.
	Summing over all such $e^{*}$, we get
	\begin{align*}
		w(M_{opt}(\mathcal{ABC})\cap \mathcal{AB})
		&\leq (1+\varepsilon)\sum_{e^{*}=\{u,v\}\in M_{opt}(\mathcal{ABC})\cap \mathcal{AB}}\left(w_{u}^{\mathcal{AB}}\left(e^{*}\right)+w_{v}^{\mathcal{AB}}\left(e^{*}\right)\right)\\
		& = (1+\varepsilon)\sum_{u\in V}w_{u}^{\mathcal{AB}}\left(M_{opt}(\mathcal{ABC})\cap\delta^{\mathcal{AB}}(u)\right)\\
		&\leq \left(1+\varepsilon\right)\sum_{u\in V}\sum_{i=1}^{n_{u}}w_{u}^{\mathcal{AB}}\left(\bar{Q}_{u,i}^{\mathcal{AB}}\right)\\
		&=(1+\varepsilon)\sum_{u\in V}w_{u}^{\mathcal{AB}}\left(\bar{Q}_{u}^{\mathcal{AB}}\right)-(1+\varepsilon)\sum_{u\in V}\sum_{i=n_{u}+1}^{b_{u}}w_{u}^{\mathcal{AB}}\left(\bar{Q}_{u,i}^{\mathcal{AB}}\right),
	\end{align*}
	where 
    the second inequality holds by the definition of $n_{u}$.

	Above all, we obtain
	\begin{align*}
		w(M_{opt}(\mathcal{ABC})\cap \mathcal{AB})
		&\leq (1+\varepsilon)\sum_{u\in V}g^{\mathcal{AB}}\left(\delta^{\mathcal{AB}}(u)\right)-(1+\varepsilon)\sum_{u\in V}\sum_{i=n_{u}+1}^{b_{u}}w_{u}^{\mathcal{AB}}\left(\bar{Q}_{u,i}^{\mathcal{AB}}\right)\\
		&=2(1+\varepsilon)\sum_{e\in \mathcal{AB}}g^{\mathcal{AB}}(e)-(1+\varepsilon)\sum_{u\in V}\sum_{i=n_{u}+1}^{b_{u}}w_{u}^{\mathcal{AB}}\left(\bar{Q}_{u,i}^{\mathcal{AB}}\right).
	\end{align*}\qed

Assume that we run Algorithm \ref{suanfa4} on the input stream $\mathcal{BC}$.
We first sort in descending order based on the potential values $w_{u}^{\mathcal{BC}}\left(\bar{Q}^{\mathcal{BC}}_{u,i}\right)$ of the top elements $\bar{Q}^{\mathcal{BC}}_{u,i} $ of the  queue whose top element belong to substream $\mathcal{C}$, followed by sorting in ascending order based on the potential function $w_{u}^{\mathcal{BC}}\left(\bar{Q}^{\mathcal{BC}}_{u,i}\right)$ of the top elements $\bar{Q}^{\mathcal{BC}}_{u,i} $ of the  queue whose top element belong to substream $\mathcal{B}$.

\begin{lemma}\label{upperbound2}
	For any stream $\mathcal{S}=\mathcal{ABC}$, it holds that
	\begin{equation*}
		w(M_{opt}\left(\mathcal{ABC}\right)\cap \mathcal{C})\leq 2(1+\varepsilon)\cdot \sum_{e\in \mathcal{BC}}g^{\mathcal{BC}}(e)-(1+\varepsilon)\sum_{u\in V}\sum_{i=b_{u}-n_{u}+1}^{b_{u}}w_{u}^{\mathcal{BC}}\left(\bar{Q}_{u,i}^{\mathcal{BC}}\right).
	\end{equation*}
\end{lemma}
{\it Proof}
	For any edge $e^{*}=\{u,v\}\in M_{opt}(\mathcal{ABC})\cap \mathcal{C}$, using Proposition \ref{lem:nodebased_weights}, we have 
$w\left(e^{*}\right)\leq(1+\varepsilon)\cdot\left(w_{u}^{\mathcal{BC}}\left(e^{*}\right)+w_{v}^{\mathcal{BC}}\left(e^{*}\right)\right)$.  
	Similar to the proof of Lemma \ref{lem:stream_property}, we conclude that
	\begin{align*}
		w(M_{opt}(\mathcal{ABC})\cap \mathcal{C})
		&\leq (1+\varepsilon)\sum_{e^{*}=\{u,v\}\in M_{opt}(\mathcal{ABC})\cap \mathcal{C}}\left(w_{u}^{\mathcal{BC}}(e^{*})+w_{v}^{\mathcal{BC}}(e^{*})\right)\\
		& =\left(1+\varepsilon\right)\sum_{u\in V}w_{u}^{\mathcal{BC}}\left(M_{opt}\left(\mathcal{ABC}\right)\cap \delta^{ \mathcal{C}}\left(u\right)\right).
	\end{align*} 
	By the definition of $n_{u}$ and the ordering of the queues according to $w_{u}^{\mathcal{BC}}\left(\cdot\right)$, we derive $\left|M_{opt}(\mathcal{ABC})\cap\delta^{\mathcal{C}}\left(u\right)\right|\leq b_{u}-n_{u}$, and then
	\begin{align*}
		w(M_{opt}(\mathcal{ABC})\cap \mathcal{C})
		&\leq\left(1+\varepsilon\right)\sum_{u\in V}\sum_{i=1}^{b_{u}-n_{u}}w_{u}^{\mathcal{BC}}\left(\bar{Q}_{u,i}^{\mathcal{BC}}\right)\\
		&=(1+\varepsilon)\sum_{u\in V}g^{\mathcal{BC}}\left(\delta^{\mathcal{BC}}(u)\right)-(1+\varepsilon)\sum_{u\in V}\sum_{i=b_{u}-n_{u}+1}^{b_{u}}w_{u}^{\mathcal{BC}}\left(\bar{Q}_{u,i}^{\mathcal{BC}}\right)\\
		&=2(1+\varepsilon)\sum_{e\in \mathcal{BC} }g^{\mathcal{BC}}(e)-(1+\varepsilon)\sum_{u\in V}\sum_{i=b_{u}-n_{u}+1}^{b_{u}}w_{u}^{\mathcal{BC}}\left(\bar{Q}_{u,i}^{\mathcal{BC}}\right).
	\end{align*}\qed

Then, in Lemma \ref{bound3}, we give lower bounds for $\sum_{u\in V}\sum_{i=n_{u}+1}^{b_{u}}w_{u}^{\mathcal{AB}}\left(\bar{Q}_{u,i}^{\mathcal{AB}}\right)$ and $\sum_{u\in V}\sum_{i=b_{u}-n_{u}+1}^{b_{u}}w_{u}^{\mathcal{BC}}\left(\bar{Q}_{u,i}^{\mathcal{BC}}\right)$, respectively. To this end, we introduce the definition of Critical Subgraph, which divide stream $\mathcal{B}$ into two substreams.

\begin{definition}[Critical Subgraph] \label{def:critical_subgraph}
	Consider a graph $G(V,E)$ specified by a stream $\mathcal{S}$ of edges. Let $\mathcal{A},\mathcal{B},\mathcal{C}$ be disjoint consecutive substreams of $\mathcal{S}$ such that $\mathcal{S}=\mathcal{ABC}$. Then, the critical subgraph of $G$ with respect to the matching $M_{alg}(\mathcal{ABC}) $ and the substreams $\mathcal{A},\mathcal{B},\mathcal{C}$, is defined as the subgraph $H=(V,E_{H}) $ such that
	\begin{align*}
		E_{H}:=\lbrace e=\{u,v\}\in \mathcal{B}\vert  e\notin Q_{u,i}^{\mathcal{AB}} \text{ and }e\notin Q_{v,j}^{\mathcal{AB}}, i=1,\cdots, n_{u}, j=1,\cdots,n_{v} \rbrace.
	\end{align*}
	
\end{definition}

\begin{lemma}\label{bound3}
	For any stream $\mathcal{ABC}$, it holds that 

(i) $\sum_{e\in E_{H} }g^{\mathcal{B}}(e)\leq (1+\varepsilon)\sum_{u\in V}\sum_{i=n_{u}+1}^{b_{u}}w_{u}^{\mathcal{AB}}\left(\bar{Q}_{u,i}^{\mathcal{AB}}\right)$;

(ii) $\sum_{e\in \mathcal{B}\setminus E_{H} }g^{\mathcal{B}}(e)\leq (1+\varepsilon)\sum_{u\in V}\sum_{i=b_{u}-n_{u}+1}^{b_{u}}w_{u}^{\mathcal{BC}}\left(\bar{Q}_{u,i}^{\mathcal{BC}}\right)$.
\end{lemma}
{\it Proof} First, we prove the validity of the first inequality. Observe that $E_{H}\subseteq \mathcal{B}\subseteq \mathcal{AB}$. For an arbitrary edge $e=\{u,v\}$ in $E_{H}$, by applying Proposition \ref{lem:nodebased_weights} to the graph $G(V,\mathcal{AB})$, we obtain $ w(e)\leq(1+\varepsilon)\cdot\left(w_{u}^{\mathcal{AB}}(e)+w_{v}^{\mathcal{AB}}(e)\right) $. Fix a maximum weight \textbf{b}$'$-matching $M_{opt}(E_{H})$ of the critical subgraph $H=(V,E_{H})$, where $b^{\prime}_{u}=b_{u}-n_{u}$, for each $u\in V$. Then, $\left|M_{opt}\left(E_{H}\right)\cap \delta^{\mathcal{AB}}\left(u\right)\right|\leq b_{u}-n_{u}$ holds for each $u\in V$. Furthermore, by the definition of $E_{H}$, each edge $e\in E_{H}$ does not appear in the first $n_{u}$ queues of its endpoint $u$. Therefore, we have
	\begin{align*}
		w(M_{opt}(E_{H}))
		&=\sum_{e\in M_{opt}(E_{H})}w(e)
		\leq (1+\varepsilon)\sum_{e=\{u,v\}\in M_{opt}(E_{H})}\left(w_{u}^{\mathcal{AB}}(e)+w_{v}^{\mathcal{AB}}(e)\right)\\
		&=(1+\varepsilon)\sum_{u\in V}w_{u}^{\mathcal{AB}}\left(M_{opt}(E_{H})\cap \delta^{\mathcal{AB}}(u)\right)\\
		&\leq (1+\varepsilon)\sum_{u\in V}\sum_{i=n_{u}+1}^{b_{u}}w_{u}^{\mathcal{AB}}\left(\bar{Q}_{u,i}^{\mathcal{AB}}\right).
	\end{align*}
	We next find a lower bound for $w(M_{opt}(E_{H}))$, which in turns yields a lower bound for $(1+\varepsilon)\sum_{u\in V}\sum_{i=n_{u}+1}^{b_{u}}w_{u}^{\mathcal{AB}}(\bar{Q}_{u,i}^{\mathcal{AB}})$.
	
	For the purpose of analysis, suppose we execute Algorithm \ref{suanfa4} on the stream $\mathcal{B}$ to find a \textbf{b}$'$-matching, with a modification to the Greedy-Construction subroutine, where the condition in line \ref{3_5} of Algorithm \ref{suanfa3} is changed from $z_{e}\neq 0$ to $z_{e}\neq 0$ and $e\in E_{H}$.
	Let $ M_{alg}\left(\mathcal{B}\vert E_{H}\right) $ denote the final reported \textbf{b}$'$-matching that considers only edges in $E_{H}$. Then $M_{alg}(\mathcal{B}|E_{H})$ is also a \textbf{b}$'$-matching of $H$. Thus, we have $w(M_{alg}(\mathcal{B}|E_{H}))\leq w(M_{opt}(E_{H}))$. We next aim to find a lower bound for $w\left(M_{alg}(\mathcal{B}|E_{H})\right)$.
	
	Fix an arbitrary edge $e\in \mathcal{B}$. 
	On the one hand, observe that if $e\in M_{alg}(\mathcal{B}|E_{H})$, then $e$ must have been added to $S^{\mathcal{B}}$. Using Proposition \ref{lem:edge_weights}, we have $w(e)=g^{\mathcal{B}}(e)+\sum_{u\in e}\sum_{e^{\prime}\in P_{u,e}^{\mathcal{B}}\setminus\{e\}}g^{\mathcal{B}}\left(e^{\prime}\right)$. Therefore,
	\begin{equation}
		w(M_{alg}(\mathcal{B}|E_{H}))
		=\sum_{e\in M_{alg}(\mathcal{B}|E_{H}) }w(e)
		=\sum_{e\in M_{alg}\left(\mathcal{B}|E_{H}\right) }\left(g^{\mathcal{B}}(e)+\sum_{u\in e}\sum_{e^{\prime}\in P_{u,e}^{\mathcal{B}}\setminus\{e\}}g^{\mathcal{B}}(e^{\prime})\right).
	\end{equation}
	On the other hand, by the definition of $g^{\mathcal{B}}\left(\cdot\right)$, we have $g^{\mathcal{B}}\left(e\right)=0$ for any $e\in E_{H}\setminus S^{\mathcal{B}}$. Moreover, due to the modification of Algorithm \ref{suanfa3}, for any $e\in S^{\mathcal{B}}\setminus M_{alg}(\mathcal{B}|E_{H})  $, there exists a neighbor $\tilde{e}\in M_{alg}(\mathcal{B}|E_{H})$, such that $e\in P_{u,\tilde{e}}^{\mathcal{B}}$. Thus, we have
	\begin{align}
		\sum_{e\in E_{H}}g^{\mathcal{B}}\left(e\right)
		&=\sum_{e\in M_{alg}(\mathcal{B}|E_{H}) }g^{\mathcal{B}}(e)+\sum_{e\in \left( E_{H} \cap S^{\mathcal{B}}\right)\setminus M_{alg}(\mathcal{B}|E_{H}) }g^{\mathcal{B}}(e)\nonumber\\
		&\leq \sum_{e\in M_{alg}\left(\mathcal{B}|E_{H}\right) }\left(g^{\mathcal{B}}(e)+\sum_{u\in e}\sum_{e^{\prime}\in P_{u,e}^{\mathcal{B}}\setminus\{e\}}g^{\mathcal{B}}(e^{\prime})\right).\nonumber
	\end{align}
	
	Combining the above two equations, we obtain that $w(M_{alg}(\mathcal{B}|E_{H}))\geq \sum_{e\in E_{H}}g^{\mathcal{B}}\left(e\right)$. Consequently, the first result holds by
	\begin{align*}
		(1+\varepsilon)\sum_{u\in V}\sum_{i=n_{u}+1}^{b_{u}}w_{u}^{\mathcal{AB}}\left(\bar{Q}_{u,i}^{\mathcal{AB}}\right)
		\geq w(M_{opt}(E_{H}))
		\geq w(M_{alg}\left(\mathcal{B}|E_{H})\right)
		\geq \sum_{e\in E_{H}}g^{\mathcal{B}}(e).
	\end{align*}
	
	Next, we establish the second inequality. Observe that $ E_{H}\subseteq \mathcal{B}\subseteq \mathcal{BC}$. For an arbitrary edge $e=\{u,v\}$ in $E_{H}$, by applying Proposition \ref{lem:nodebased_weights} to the graph $G(V,\mathcal{BC})$, we obtain $ w(e)\leq(1+\varepsilon)\cdot\left(w_{u}^{\mathcal{BC}}(e)+w_{v}^{\mathcal{BC}}(e)\right) $. Fix a maximum weight \textbf{b}$''$-matching $M_{opt}(\mathcal{B}\setminus E_{H})$ of the subgraph $G(V,\mathcal{B}\setminus E_{H})$, where $b^{\prime\prime}_{v}=n_{v}$, for each $v\in V$. Then,
	\begin{align*}
		w(M_{opt}(\mathcal{B}\setminus E_{H}))
		&=\sum_{e\in M_{opt}(\mathcal{B}\setminus E_{H})}w(e)
		\leq (1+\varepsilon)\sum_{e=\{u,v\}\in M_{opt}(\mathcal{B}\setminus E_{H})}\left(w_{u}^{\mathcal{BC}}(e)+w_{v}^{\mathcal{BC}}(e)\right)\\
		&=(1+\varepsilon)\sum_{u\in V}w_{u}^{\mathcal{BC}}\left(M_{opt}(\mathcal{B}\setminus E_{H})\cap \delta^{\mathcal{BC}}(u)\right)\\
		&\leq (1+\varepsilon)\sum_{u\in V}\sum_{i=b_{u}-n_{u}+1}^{b_{u}}w_{u}^{\mathcal{BC}}\left(\bar{Q}_{u,i}^{\mathcal{BC}}\right),
	\end{align*}
	where the last inequality is derived from the ordering of the queue.
	
	Suppose we execute Algorithm \ref{suanfa4} on the stream $\mathcal{B}$ to find a \textbf{b}$''$-matching, with a modification to the Greedy-Construction subroutine, where the condition in line \ref{3_5} of Algorithm \ref{suanfa3} is changed from $z_{e}\neq 0$ to $z_{e}\neq 0$ and $e\in \mathcal{B}\setminus E_{H}$.
	Let $ M_{alg}\left(\mathcal{B}|\left(\mathcal{B}\setminus E_{H}\right)\right) $ denote the final reported \textbf{b}$''$-matching that considers only edges in $\mathcal{B}\setminus E_{H}$. Then $ M_{alg}\left(\mathcal{B}|\left(\mathcal{B}\setminus E_{H}\right)\right) $ is also a \textbf{b}$''$-matching of $H$. Thus, we have $w\left(M_{alg}\left(\mathcal{B}|\left(\mathcal{B}\setminus E_{H}\right)\right)\right)\leq w(M_{opt}(\mathcal{B}\setminus E_{H}))$.
	Following an analogous analysis to the proof of the first inequality, we conclude that
	\begin{align*}
		\sum_{e\in \mathcal{B}\setminus E_{H} }g^{\mathcal{B}}(e)
		&\leq w(M_{alg}(\mathcal{B}|(\mathcal{B}\setminus E_{H})))
		\leq  w(M_{opt}(\mathcal{B}\setminus E_{H}))\\
		&\leq (1+\varepsilon)\sum_{u\in V}\sum_{i=b_{u}-n_{u}+1}^{b_{u}}w_{u}^{\mathcal{BC}}\left(\bar{Q}_{u,i}^{\mathcal{BC}}\right).
	\end{align*}
\qed

\begin{theorem} \label{thm:approximation}
	Let $0<\varepsilon\leq\frac{1}{10}$ and \(0 < \beta < \frac{\varepsilon}{9}\). The Algorithm \ref{alg:lookahead} is a $\left(3+\varepsilon\right)$-approximation algorithm using $O\left(\frac{\left|M_{\max}\right|}{\varepsilon^{2}} \cdot \log \frac{W}{\varepsilon} \cdot \log\left(W \cdot \left|M_{\max}\right|\right)\right) $ edges, with an update time of $O\left(\frac{1}{\varepsilon^{2}}\cdot \log^{2}\left(W \cdot \left|M_{\max}\right|\right)\right)$ per element,
	where $M_{\max}$ denotes the maximum cardinality \textbf{b}-matching, $W$ denotes the maximum ratio between two non-zero weights.
\end{theorem}
{\it Proof}  Suppose the input stream is $ \mathcal{S} $. Firstly, we prove the approximation ratio of the algorithm.
Consider the active window $W_{t}=\{e_{i}:\max\left(t-L+1,1\right)\leq i \leq t\}$. If Algorithm \ref{alg:lookahead} returns the result $M_{alg}^{S_{1}}$, then its approximation ratio is identical to that of the underlying streaming algorithm, which is $2+\varepsilon$. Therefore, We aim to show that \( w(M_{opt}(W_{t})) \leq (3+\varepsilon) \cdot w\left(M_{alg}^{S_2} \right)\).

At time $t$, let $S_{1}$ and $S_{2}$ denote the first and second stacks, when the \textbf{while} loop (line \ref{1_2} to line \ref{1_20}) of Algorithm \ref{alg:lookahead} terminates. Let $s_{i}$ denote the creation time of stack $S_{i}$, i.e., $S_{i}$ is initialized when element $ e_{s_{i}} $ arrives. 
Let $\mathcal{S}_{i}$ denote the substream related to the stack $S_{i}$, is defined as $\mathcal{S}_{i}=\{e_{s_{i}},e_{s_{i}+1}, \cdots,e_{t}\}$.
Note that during the execution of the algorithm prior to time $t$, there may exist intermediate stacks $S_{r}$ between $S_{1}$ and $S_{2}$, which were subsequently removed due to the condition in line \ref{1_11} of Algorithm \ref{alg:lookahead}. 
Let $t^{*}$ denote the time when stacks $S_{1}$ and $S_{2}$ became adjacent. Denote the corresponding stacks of $S_{1}$ and $S_{2}$ at time $t^{*}$ as $S_{1}^{*}$ and $S_{2}^{*}$.
Let $\mathcal{S}_{1}^{*}=\{e_{s_{1}},\cdots, e_{t^{*}}\}$ and $\mathcal{S}_{2}^{*}=\{e_{s_{2}},\cdots, e_{t^{*}}\}$.

From the condition in line \ref{1_7} of Algorithm \ref{alg:lookahead}, it follows that $ \sum_{e\in \mathcal{S}_{2}^{*}}g^{\mathcal{S}_{2}^{*}}\left(e\right)\geq \left(1-\beta\right)\sum_{e\in \mathcal{S}_{1}^{*}}g^{\mathcal{S}_{1}^{*}}\left(e\right)$. 
The substreams $\mathcal{S}_{1}$ and $\mathcal{S}_{2}$ corresponding to the final stacks $S_{1}$ and $S_{2}$ can be expressed as $\mathcal{S}_{1}=\mathcal{S}_{1}^{*}C$ and $\mathcal{S}_{2}=\mathcal{S}_{2}^{*}C$, where \( C \) represents the set of elements that arrived after \( t^* \). 
Let $\mathcal{A}=\mathcal{S}_{1}\setminus \mathcal{S}_{2},\mathcal{B}=\mathcal{S}_2^*,\mathcal{C}=C$. Then, according to Lemma \ref{lem:stream_property} and Lemma \ref{upperbound2}, we get that
\begin{align*}
	w(M_{opt}(\mathcal{ABC}))&=w(M_{opt}(\mathcal{ABC})\cap \mathcal{AB})+w(M_{opt}(\mathcal{ABC})\cap \mathcal{C})\\
	&\leq 2(1+\varepsilon)\cdot\sum_{e\in \mathcal{AB}} g^{\mathcal{AB}}(e)-(1+\varepsilon)\sum_{u\in V}\sum_{i=n_{u}+1}^{b_{u}}w_{u}^{\mathcal{AB}}\left(\bar{Q}_{u,i}^{\mathcal{AB}}\right)\\
	&+2(1+\varepsilon)\cdot \sum_{e\in \mathcal{BC}} g^{\mathcal{BC}}(e)-(1+\varepsilon)\sum_{u\in V}\sum_{i=b_{u}-n_{u}+1}^{b_{u}}w_{u}^{\mathcal{BC}}\left(\bar{Q}_{u,i}^{\mathcal{BC}}\right)\\
	&\leq 2(1+\varepsilon)\cdot\left(\sum_{e\in \mathcal{AB}} g^{\mathcal{AB}}(e)+\sum_{e\in \mathcal{BC}} g^{\mathcal{BC}}(e)\right)-\sum_{e\in E_{H}}g^{\mathcal{B}}(e)-\sum_{e\in \mathcal{B}\setminus E_{H}}g^{\mathcal{B}}(e)\\    
	&\leq \frac{2(1+\varepsilon)}{1-\beta}\cdot \sum_{e\in \mathcal{B}}g^{\mathcal{B}}(e)+2(1+\varepsilon)\cdot \sum_{e\in \mathcal{BC}} g^{\mathcal{BC}}(e)-\sum_{e\in \mathcal{B}}g^{\mathcal{B}}(e)\\
	&\leq (1+3\varepsilon)\cdot \sum_{e\in \mathcal{B}}g^{\mathcal{B}}(e)+2(1+\varepsilon)\cdot \sum_{e\in \mathcal{BC}} g^{\mathcal{BC}}(e)\\
	&\leq (3+5\varepsilon)\cdot \sum_{e\in \mathcal{BC}} g^{\mathcal{BC}}(e)
	\leq(3+5\varepsilon)\cdot w\left(M_{alg}^{\mathcal{BC}}\right),
\end{align*}
where the second inequality follows from Lemma \ref{bound3}, the third inequality follows from line \ref{1_7} of Algorithm \ref{alg:lookahead}, and the last inequality follows from
\begin{align*}
	\begin{split}
		&w\left(M_{alg}^{\mathcal{BC}}\right)
		=\sum_{e\in M_{alg}^{\mathcal{BC}}}w\left(e\right)
		=\sum_{e\in M_{alg}^{\mathcal{BC}}}\left(g^{\mathcal{BC}}\left(e\right)+\sum_{u\in e}\sum_{e^{\prime}\in P_{u,e}\setminus\{e\}}g^{\mathcal{BC}}\left(e^{\prime}\right)\right) \\
		\geq &\sum_{e\in \mathcal{BC}\setminus S^{\mathcal{BC}}}g^{\mathcal{BC}}\left(e\right)+\sum_{e\in M_{alg}\left(\mathcal{BC}\right) }g^{\mathcal{BC}}\left(e\right)+\sum_{e\in S^{\mathcal{BC}}\setminus M_{alg}\left(\mathcal{BC}\right) }g^{\mathcal{BC}}\left(e\right)=\sum_{e\in \mathcal{BC}} g^{\mathcal{BC}}\left(e\right).
	\end{split}
\end{align*}

Note that $\mathcal{ABC}$ is a continuous substream that includes all elements within the active window $W_{t}$, while $\mathcal{BC}$ is a substream entirely contained within $W_{t}$. Therefore, the approximation ratio is established by
\begin{align*}
	w\left(M_{opt}\left(W_{t}\right)\right)
	\leq w\left(M_{opt}\left(\mathcal{ABC}\right)\right)    
	\leq\left(3+5\varepsilon\right)w\left(M_{alg}^{\mathcal{BC}}\right)
	=\left(3+5\varepsilon\right)w\left(M_{alg}^{S_{2}}\right),
\end{align*}
where $M_{opt}\left(W_{t}\right)$ and $M_{alg}^{S_{2}}$ denote the optimal solution and the output of Algorithm \ref{alg:lookahead}, respectively, for the maximum weight \textbf{b}-matching problem on the edge-stream $\mathcal{S}$.

Next, we analyze the space complexity of the algorithm. Let $k$ denote the number of stacks maintained by the algorithm at any time $t$. We show that $k= O(\beta^{-1} \log \sigma)$. To establish this bound, we observe that for each index \( i \in \{1,\cdots ,k-2\} \), 
	$\sum_{e\in \mathcal{S}_{i+2} }g^{\mathcal{S}_{i+2}}\left(e\right)<\sum_{e\in \mathcal{S}_{i} }g^{\mathcal{S}_{i}}\left(e\right)$ holds
due to the condition in line \ref{1_7} of Algorithm \ref{alg:lookahead}.
Since \( \frac{1}{1 - \beta} > 1 + \beta \), we can derive
\begin{equation*}
	\sum_{e\in \mathcal{S}_{i} }g^{\mathcal{S}_{i}}\left(e\right)>\frac{1}{1 - \beta} \cdot \sum_{e\in \mathcal{S}_{i+2} }g^{\mathcal{S}_{i+2}}\left(e\right)>\left(1 + \beta\right)\cdot \sum_{e\in \mathcal{S}_{i+2} }g^{\mathcal{S}_{i+2}}\left(e\right),
\end{equation*}
and thus,
\begin{equation*}
	\sum_{e\in \mathcal{S}_{1} }g^{\mathcal{S}_{1}}\left(e\right)\geq (1 + \beta)^{\lceil k/2 \rceil-1} \cdot \sum_{e\in \mathcal{S}_{k} }g^{\mathcal{S}_{k}}\left(e\right).
\end{equation*}
Based on the definition of $\sigma$, it holds that
\begin{equation*}
	\frac{w\left(M_{opt}\left(\mathcal{S}_1\right)\right)}{w\left(M_{opt}\left(\mathcal{S}_{k}\right)\right)} \leq \frac{w(M_{opt}(\mathcal{S}))}{w_{\min}}\leq W \cdot \left|M_{\max}\right| \triangleq \sigma,
\end{equation*}
where \(w_{\min} = \min\{w(e) : e \in \mathcal{S}\}\).
Then, using the approximation ratio of the underlying streaming algorithm, we have
\begin{equation*}
	\sum_{e\in \mathcal{S}_{1} }g^{\mathcal{S}_{1}}\left(e\right)\leq w\left(M_{opt}\left(\mathcal{S}_1\right)\right)\leq \sigma\cdot  w\left(M_{opt}\left(\mathcal{S}_{k}\right)\right)
	\leq 2(1+\varepsilon)\sigma \cdot \sum_{e\in \mathcal{S}_{k} }g^{\mathcal{S}_{k}}\left(e\right).
\end{equation*}

Thus, we obtain $(1+\beta)^{\lceil k/2 \rceil-1} \leq 2(1+\varepsilon)\sigma$, leading to
\begin{equation*}
	k \leq 2\left(\log_{1 + \beta} ((2+2\varepsilon)\sigma)+1\right) = O\left(\beta^{-1} \cdot \log \sigma \right).
\end{equation*}

According to Theorem 49 in reference \cite{huang2024semi}, each stack stores at most $O(\log_{1+\varepsilon}(W/\varepsilon) \cdot |M_{\max}|) $ edges, where $|M_{\max}|$ denotes the maximum cardinality of a \textbf{b}-matching within the active window $W_{t}$. Therefore, the overall memory of Algorithm \ref{alg:lookahead} is $O\left(\frac{\left|M_{\max}\right|}{\varepsilon\cdot\beta} \cdot \log \frac{W}{\varepsilon} \cdot \log\sigma\right) $.

Finally, we prove the time complexity of the algorithm.
Algorithm \ref{suanfa1} processes each edge in $O\left(\Vert \textbf{b}\Vert_{\infty}\right)$ time.
We also note that the update operations of while loop of Algorithm \ref{alg:lookahead} can be done in time $O\left(k^{2}\right)$ because there can be at most $k$ removals, and each takes $O\left(k\right)$ time to find. 
Algorithm \ref{alg:lookahead} invokes Algorithm \ref{suanfa1} exactly $k+1$ times per element and Algorithm \ref{suanfa3} one time, resulting in a total time complexity of $O\left(\frac{1}{\varepsilon^{2}}\cdot \log^{2}\left(W \cdot \left|M_{\max}\right|\right)\right)$.
\qed

\section{Conclusions}\label{sec5}

In this paper, we present an improved approximation algorithm for the maximum weight \textbf{b}-matching problem in the sliding window model. The algorithm operates in semi-streaming space and achieves polylogarithmic update time under the standard assumption on edge weights. Our approach combines streaming \textbf{b}-matching techniques with the smooth histogram framework, with adaptations to handle edge expiration. This result improves the best known approximation ratio in the sliding window model and matches the state of the art for both maximum matching and maximum weight matching in this setting.

\begin{credits}
	
\subsubsection{\ackname} This research was supported in part by the National Natural Science Foundation of
China under grant number 12301415 and 12171444, and was also supported in part by the Natural Science Foundation of Shandong Province under grant number ZR2023QA011. 
\subsubsection{\discintname} The authors have no competing interests.

\end{credits}
%
%
%
%

\end{document}